\documentclass[preprint,12pt]{elsarticle}
\usepackage[T1]{fontenc}
\usepackage{lmodern}
\usepackage{amsmath,amssymb,amsthm}
\usepackage{booktabs}
\usepackage{graphicx}
\usepackage[colorlinks=true,linkcolor=blue,citecolor=blue,urlcolor=blue]{hyperref}
\usepackage[margin=2.5cm]{geometry}
\biboptions{numbers,sort}
\graphicspath{{figures/}}
\makeatletter
\def\ps@pprintTitle{\let\@oddhead\@empty\let\@evenhead\@empty\def\@oddfoot{\footnotesize\itshape Preprint\hfill\today}\let\@evenfoot\@oddfoot}
\makeatother
\newtheorem{proposition}{Proposition}
\newtheorem{corollary}{Corollary}

\begin{document}

\begin{frontmatter}

\title{Does world economic growth add wealth? A ledger of the market, nature, the future and knowledge}

\author[hust,vinuni]{Toan Thang Nguyen\corref{cor}}
\cortext[cor]{Author for correspondence. Email: Thang.NT227068@sis.hust.edu.vn}
\affiliation[hust]{organization={Hanoi University of Science and Technology (HUST)},city={Hanoi},country={Vietnam}}
\affiliation[vinuni]{organization={Center for Environmental Intelligence, VinUniversity},city={Hanoi},country={Vietnam}}

\begin{abstract}
Since the industrial revolution, world output has grown far faster than the number of people who produce it. We ask whether this growth adds wealth to the world or moves wealth away from parties outside the market, namely nature and the people who will live later. We build a world ledger that records each year the investment made through markets, the stocks of nature drawn down, the damage passed to the future through greenhouse gases and the value of new knowledge. We show that, at the central social cost of carbon, market investment is almost exactly offset by the depletion of nature and by climate damage. The sign of this material ledger depends on the discount rate behind the price of carbon and on how that price is extended to earlier years. Exergy drawn from nature grew at more than half the rate of world output, so growth has decoupled from this draw only in part. Energy does not explain the productivity residual of growth accounting, which is the remaining positive entry. Valued through the productivity of all wealth, this residual makes the ledger positive, but it measures more than new knowledge and is the least certain entry.
\end{abstract}


\end{frontmatter}

\section{Introduction}
\label{sec:intro}

For most of history, total output grew about as fast as population, so that output per person changed little~\cite{galor2000population, kremer1993population}.
The industrial revolution broke this pattern by putting coal, and later oil and gas, to work in production~\cite{wrigley2010energy, stern2012industrial}.
Since the middle of the twentieth century, output, energy use and material use have all risen at rates without precedent~\cite{steffen2015acceleration, krausmann2009materials}.
For the world as a whole, does growth add wealth, or does it move wealth away from parties outside the market, such as nature and future generations~\cite{georgescu1971entropy, dasgupta2021economics}?

Two bodies of work on the sources of growth answer this question in different ways~\cite{stern2012industrial}.
Growth accounting attributes most of the rise in output per worker to a residual that capital and labour do not explain~\cite{solow1957technical}.
Endogenous growth theory reads this residual as the return to ideas, which many firms can use at the same time without using them up~\cite{romer1990endogenous}.
Spending on research builds a stock of such knowledge, which can be measured and valued as capital~\cite{griliches1979rd, corrado2009intangible}.
A second view, rooted in thermodynamics, holds that much of the same residual reflects the growing use of energy and the efficiency with which energy is turned into useful work~\cite{ayres2005accounting, warr2010exergy}.
Estimates of the weight of energy in production that follow this view are far larger than the share of energy in total costs~\cite{kummel2014energy, stern2011energy}.
The two views therefore disagree on whether growth draws mainly on knowledge or mainly on the stocks of nature.

A third body of work measures sustainability by the change in the total wealth of a society, which includes produced, human and natural capital~\cite{dasgupta2000net, arrow2004consuming}.
The underlying theory shows that this change, valued at the right prices, equals the present value of the future changes in consumption~\cite{weitzman1976welfare, hamilton2007savings}.
Applied measures of this kind, known as genuine savings or adjusted net savings, subtract the depletion of natural resources and the damage from pollution~\cite{pearce1993capital, hamilton1999genuine}.
Estimates of comprehensive wealth now exist for most countries of the world~\cite{lange2018cwon, managi2018iwr, polasky2015inclusive}.
These estimates, however, value carbon dioxide at a low price, and they seldom ask whether the gains of the market are matched by losses elsewhere~\cite{arrow2012sustainability}.
Recent estimates of the social cost of carbon are several times higher than the prices used in these accounts~\cite{rennert2022scc, epa2023scghg}.
Whether world growth still adds wealth at such prices, and whether the answer holds in physical units, has not been settled~\cite{dasgupta2021economics}.

This paper addresses three questions about the growth of the world economy.
First (Q1), once nature and the future enter the same ledger as the market, as wealth accounting recommends~\cite{arrow2012sustainability, polasky2015inclusive}, does the world still add wealth each year?
Second (Q2), how fast has the exergy drawn from nature grown relative to output, and how much has better use of it added~\cite{brockway2024pfu}?
Third (Q3), is the remaining positive entry knowledge, as growth theory holds~\cite{romer1990endogenous}, or energy that growth accounting misses, as the thermodynamic view holds~\cite{ayres2005accounting}?

Our main contributions are as follows.
First, we combine adjusted net savings for most countries of the world with a carbon price that follows the social cost of carbon by year of emission~\cite{worldbank2024wdi, epa2023scghg}.
Unlike the published accounts, which show steady positive wealth creation~\cite{hamilton1999genuine, lange2018cwon}, this ledger shows that the damage passed to the future almost fully offsets market investment at the central price.
Whether a small gain or a small loss remains depends on how strongly future damage is discounted~\cite{nordhaus2017revisiting}.
Second, measured in exergy~\cite{marshall2024pfudata}, world output has decoupled only in part from the draw on nature since the early 1970s.
Third, because energy grew more slowly than capital and labour in a panel of countries~\cite{feenstra2015pwt}, no constant weight of energy can shrink the productivity residual of growth accounting after 1971.
The thermodynamic view, in contrast, attributes much of this residual to energy~\cite{kummel2014energy}.
Valued through the productivity of all wealth~\cite{arrow2012sustainability}, this residual decides the sign of the whole ledger.
Most of this value comes from measured productivity rather than from the weight of energy.

\section{Methods}
\label{sec:methods}

\begin{figure}[t]
\centering
\includegraphics[width=\textwidth]{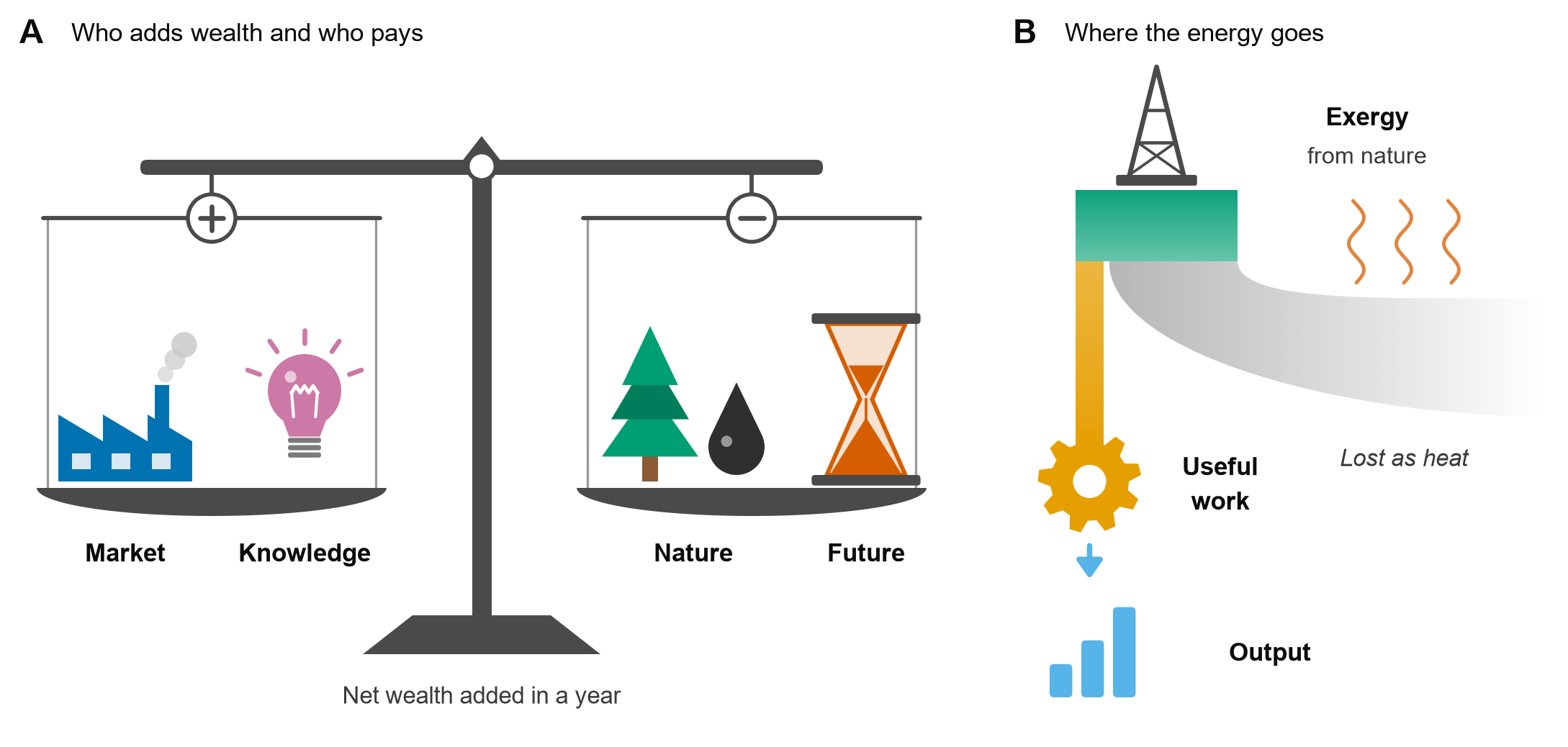}
\caption{\textbf{The world ledger adds the investment made through markets and the value of new knowledge, and subtracts what is drawn from nature and what is passed to the future.} (A) The left pan holds what adds to world wealth and the right pan holds what is taken from it. Market investment is gross national saving minus the wear of capital plus spending on education ($S_t-D_t+B_t$). Knowledge enters with the value $V_t$. Nature is the depletion of energy, minerals and forests ($R^e_t+R^m_t+R^f_t$). The future bears the damage from greenhouse gases emitted in the year ($p_tG_t$). Damage from fine particles ($H_t$) is subtracted as well and is not drawn. The scale shows the question that the ledger answers and is not drawn to any measured weight. (B) Primary exergy drawn from nature ($X^p_t$) is converted into useful exergy ($X^u_t$) and then into output, and the rest is lost as heat. Colours mark the three sources of output growth, namely the amount drawn (green), conversion efficiency (orange) and output per unit of useful exergy (blue), as in Figure~\ref{fig:exergy} (SI, equation~\eqref{S-eq:decomp}). The widths of the streams are for illustration only.}
\label{fig:scheme}
\end{figure}

This section defines the world ledger, the price given to greenhouse gases, the physical decomposition of growth and the two ways of valuing knowledge.
Figure~\ref{fig:scheme} shows the ledger and the physical chain of growth in words, and Table~\ref{tab:symbols} lists the symbols.

\subsection{The world ledger}
\label{sec:ledger}

The ledger follows the theory of comprehensive wealth, in which the change in wealth, valued at prices that reflect social value, measures the change in social welfare~\cite{dasgupta2000net, arrow2012sustainability}.
For each year $t$ the net wealth created by the world is
\begin{equation}
\Delta W_t = \left(S_t - D_t + B_t\right) - \left(R^e_t + R^m_t + R^f_t\right) - H_t - p_t\,G_t + V_t .
\label{eq:ledger}
\end{equation}
The first bracket is market investment and the second bracket is the depletion of nature.
The last three terms are the damage from fine particles, the damage passed to the future and the value of new knowledge.
We express every term as a share of the gross national income of the countries that report all terms in that year.
Climate damage is the exception and is a share of world income (SI, section~\ref{S-sec:data}).
This mix of shares assumes that countries without data save and deplete at the same rates as countries with data.
Without the knowledge term, the ledger equals adjusted net savings in which the carbon price is replaced by the social cost of carbon~\cite{hamilton1999genuine, lange2018cwon}.
The carbon price at which the ledger without knowledge is exactly zero is called the balancing carbon price (SI, equation~\eqref{S-eq:balance}).

\begin{table}[t]
\centering
\caption{Symbols of the ledger and of the decomposition of growth.}
\label{tab:symbols}
\begin{tabular}{ll}
\toprule
Symbol & Meaning \\
\midrule
\multicolumn{2}{l}{\emph{World ledger}} \\
$S_t$ & Gross national saving in year $t$ \\
$D_t$ & Consumption of fixed capital \\
$B_t$ & Public spending on education \\
$R^e_t$, $R^m_t$, $R^f_t$ & Depletion of energy resources, of minerals and of forests \\
$H_t$ & Damage from fine particulate pollution \\
$G_t$ & Emissions of greenhouse gases, in tonnes of carbon dioxide equivalent \\
$p_t$ & Social cost of one tonne emitted in year $t$ \\
$V_t$ & Value of new knowledge \\
$W_t$ & Comprehensive wealth (produced, human and natural capital) \\
\midrule
\multicolumn{2}{l}{\emph{Physical decomposition}} \\
$Y_t$ & World output at constant prices \\
$X^p_t$ & Primary exergy drawn from nature \\
$X^u_t$ & Useful exergy delivered to final uses \\
\midrule
\multicolumn{2}{l}{\emph{Knowledge}} \\
$\gamma$ & Output elasticity of energy \\
$\delta$ & Rate at which the stock of research knowledge wears out \\
\bottomrule
\end{tabular}
\end{table}

\subsection{The price of greenhouse gases}
\label{sec:price}

The price $p_t$ follows the social cost of carbon of the United States Environmental Protection Agency, which is stated by year of emission and by near term discount rate~\cite{epa2023scghg}.
These values combine several damage models, among them the model of Rennert and colleagues, and the central value uses a discount rate of two percent~\cite{rennert2022scc}.
We let the price grow between emission years at the rate implied by its values for 2020 and 2030, and we extend this path back to 1990 (SI, equation~\eqref{S-eq:price}).
The same construction at discount rates of two and a half and one and a half percent gives a lower and an upper path.
The agency does not report a path before 2020.
We therefore also hold the price at its value for 2020 in all earlier years, which bounds past damage from above (SI, Table~\ref{S-tab:flat}).
The price is applied to the emissions of all greenhouse gases in carbon dioxide equivalent, and these emissions include land use~\cite{owid2024co2}.

\subsection{Physical decomposition of growth}
\label{sec:exergy}

Exergy is the part of energy that can do work.
World output can be written as the primary exergy drawn from nature, times the share of it delivered as useful exergy, times the output obtained per unit of useful exergy.
Growth of output is therefore exactly the sum of three growth rates (SI, equation~\eqref{S-eq:decomp}).
The first rate measures how much more exergy is drawn, the second measures the efficiency of conversion, and the third measures how much output each unit of useful work yields.
Exergy data come from the world totals of the country level primary, final and useful database~\cite{marshall2024pfudata, brockway2024pfu}.
Output is world output at constant prices~\cite{worldbank2024wdi}, so both sides cover the whole world.
The ratio of the growth of primary exergy to the growth of output is the elasticity that studies of decoupling report~\cite{haberl2020decoupling}.
The decomposition is an identity, so it describes the physical sources of growth without showing cause.

\subsection{Knowledge}
\label{sec:knowledge}

The growth of total factor productivity, as measured in the Penn World Table, is the part of output growth that capital and labour do not explain~\cite{feenstra2015pwt, solow1957technical}.
If energy enters production with output elasticity $\gamma$, part of this productivity belongs to energy, and the rest is the productivity residual (SI, Proposition~\ref{S-prop:split}).
This residual contains new knowledge, changes in institutions, changes in the allocation of resources, changes in the use of capacity and errors of measurement.
We therefore read its value as an upper estimate of the value of new knowledge.
We estimate $\gamma$ from a panel of countries over five years, over twenty years and in levels (SI, section~\ref{S-sec:gamma}).
Because the outcome and the regressor share the growth of capital and labour, we also let capital and labour enter the regression freely.
Energy is measured either as primary energy or as useful exergy.
We then value knowledge in two ways.
The first counts the net investment in a stock of research built from spending on research and development, which wears out at rate $\delta$~\cite{griliches1979rd}.
The second follows Arrow and colleagues and treats the growth of the productivity residual as a rise in the productivity of the whole of comprehensive wealth~\cite{arrow2012sustainability}.
Comprehensive wealth comes from the Changing Wealth of Nations accounts of the World Bank~\cite{lange2018cwon}.
These accounts value natural capital with their own prices, which differ from the carbon prices of our ledger.
The next section applies these tools to the three questions.

\section{Results}
\label{sec:results}

Using the ledger, the exergy decomposition and the split of productivity, the three parts of this section answer Q1, Q2 and Q3 in turn.

\subsection{Market investment is offset by nature and by the future}
\label{sec:q1}

\begin{figure}[t]
\centering
\includegraphics[width=\textwidth]{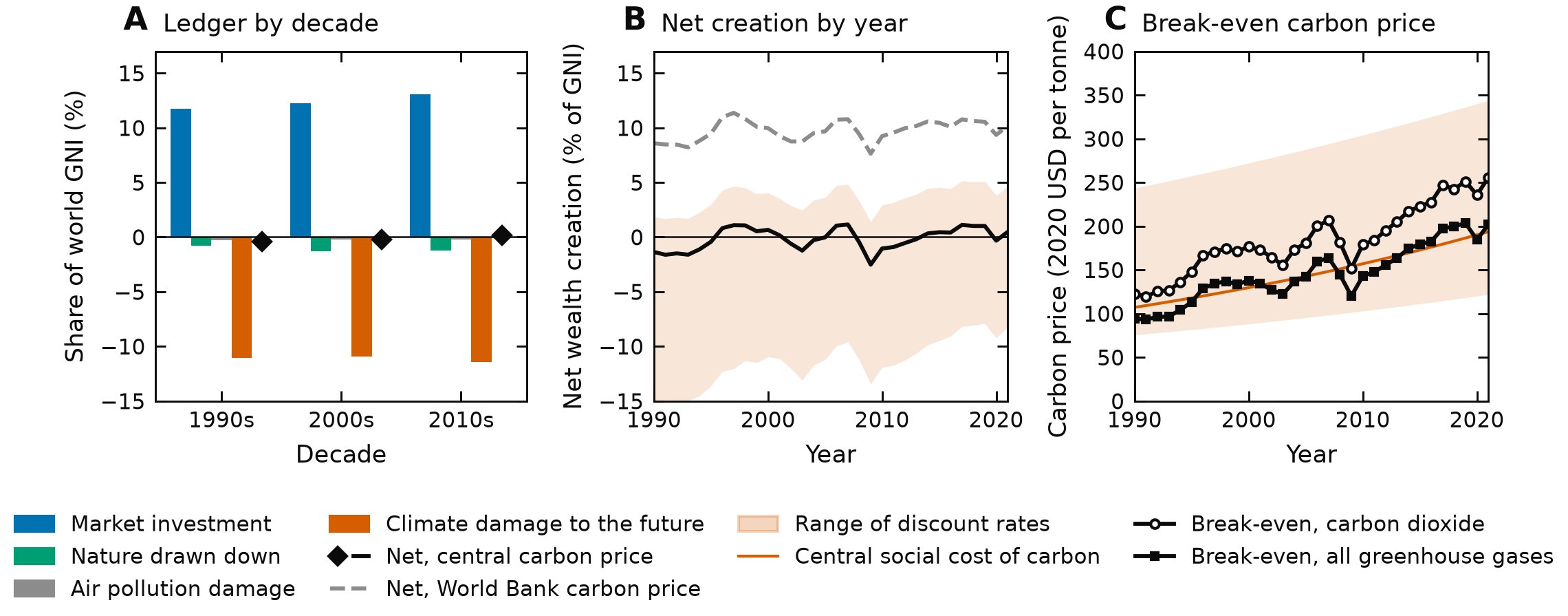}
\caption{\textbf{At the central social cost of carbon, market investment is offset by the depletion of nature and by the damage passed to the future.} (A) Entries of the ledger averaged over the 1990s, the 2000s and the years 2010 to 2021, with the net result shown by the diamond. (B) Net wealth creation by year at the central carbon price (black line), over the range of discount rates (shaded band) and at the carbon price of the published accounts (dashed line). (C) Carbon price at which net creation is zero, for carbon dioxide alone (open circles) and for all greenhouse gases (filled squares), against the social cost of carbon (line and band). Climate damage is a share of world income. The other entries are shares of the gross national income of the reporting countries, which number between 88 and 149 and cover between 73 and 97 percent of world income.}
\label{fig:ledger}
\end{figure}

Figure~\ref{fig:ledger}A shows the four material entries of the ledger, averaged over each decade since 1990.
We observe that market investment is large and steady and equals about one eighth of world income.
The depletion of nature and the damage from fine particles are much smaller.
In contrast, the damage passed to the future through greenhouse gases is almost as large as market investment.
As a result, the net wealth created by the world is close to zero in each of the three decades.

Figure~\ref{fig:ledger}B shows that this balance holds year by year as well as on average.
At the central carbon price, net creation stays within a few percent of world income on either side of zero.
At the carbon price that the published accounts use, the same data give a steady and clearly positive net creation.
The difference between the two lines comes from the value given to greenhouse gases, because the published accounts price only carbon dioxide and at a low price.
Over the range of discount rates, net creation is positive for the higher rate and clearly negative for the lower rate.
The sign of the material ledger is therefore set by the discount rate behind the price of carbon.

Figure~\ref{fig:ledger}C shows the balancing carbon price, the price at which the ledger is exactly zero.
This price rises over time together with the central social cost of carbon and stays close to it throughout.
Intuitively, emissions per unit of world income fell at about the rate at which the price path rises, so climate damage kept a nearly constant share of income.
Part of this match comes from our construction, because the price before 2020 grows at the rate that the agency states for later years.
A price held at its value for 2020 bounds past damage from above.
With this price, the material ledger is clearly negative in the 1990s and approaches zero only after 2010 (SI, Table~\ref{S-tab:flat}).
The answer to Q1 is that the world adds little or no material wealth at the central social cost of carbon.
Whether the small remainder is a gain or a loss depends on the discount rate.

\subsection{Exergy drawn from nature grew at more than half the rate of output}
\label{sec:q2}

\begin{figure}[t]
\centering
\includegraphics[width=\textwidth]{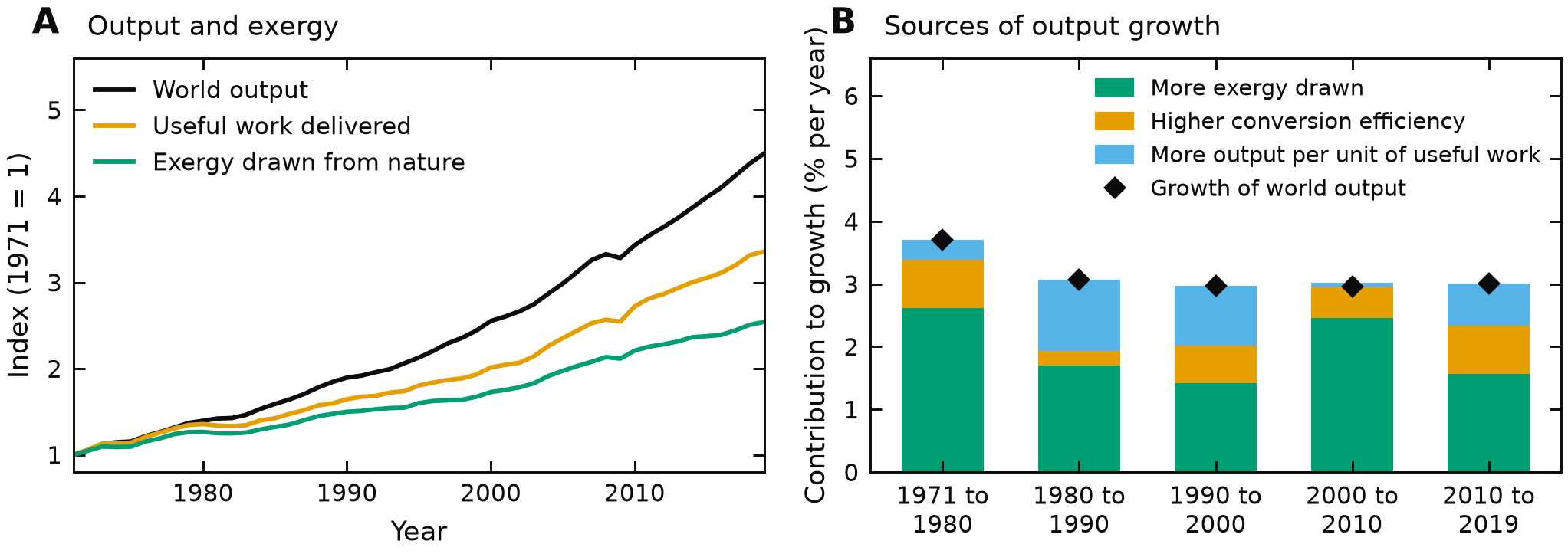}
\caption{\textbf{Exergy drawn from nature has grown at more than half the rate of world output since 1971.} (A) World output, useful exergy and primary exergy, each relative to its value in 1971. (B) Average yearly growth of world output (diamonds) split into growth of primary exergy drawn, growth of conversion efficiency and growth of output per unit of useful exergy. Output is world output at constant prices, and exergy is the world total.}
\label{fig:exergy}
\end{figure}

Turning to physical units, Figure~\ref{fig:exergy}A shows world output, the primary exergy drawn from nature and the useful exergy delivered to final uses since 1971.
We observe that output grew fastest, useful exergy grew more slowly, and primary exergy grew slowest.
The gap between the two exergy curves is the gain in conversion efficiency.
Even so, only a small part of the exergy drawn from nature reached final uses as useful work, and the rest was lost as heat.

Figure~\ref{fig:exergy}B splits the growth of world output into its three physical sources for each decade.
More exergy drawn from nature is the largest term in every decade.
Over the whole period, primary exergy grew at more than half the rate of output (62 percent), so output has decoupled from the draw only in part.
Higher conversion efficiency and more output per unit of useful work each add about a fifth.
The share of the first term was highest in the 1970s and the 2000s, and it fell below one half only in the 1990s.
Intuitively, most growth has gone together with a faster draw on the stocks of nature, and better use of what is drawn has added a smaller part.
Because the decomposition is an identity, these shares describe growth in physical units and do not show what caused it.
The answer to Q2 is that the draw of exergy from nature grew at more than half the rate of output, and better use of it added the rest.

\subsection{The productivity residual is not energy, and its value decides the sign}
\label{sec:q3}

\begin{figure}[t]
\centering
\includegraphics[width=\textwidth]{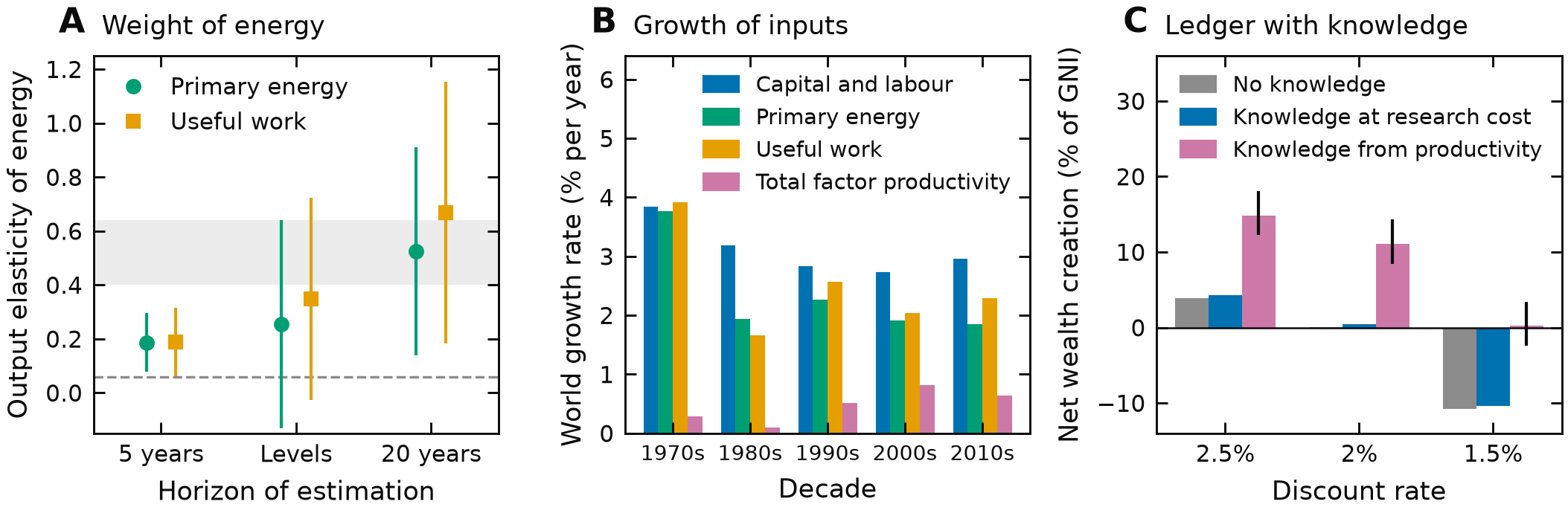}
\caption{\textbf{Energy cannot account for the productivity residual, but the value given to this residual decides the sign of the ledger.} (A) Output elasticity of energy estimated over five years, in levels and over twenty years, for primary energy (circles) and useful exergy (squares), with 95 percent confidence intervals. The dashed line marks the share of energy in costs, and the shaded band marks the range reported by the thermodynamic view. (B) Average yearly growth of capital and labour combined, of the two measures of energy and of total factor productivity in each decade. (C) Net wealth creation over 1997 to 2019, the years with data on research spending, without knowledge, with knowledge at the cost of research and with knowledge valued through productivity, for the three discount rates behind the carbon price. The bar shows the median and the vertical line the range over eight values of the weight of energy, namely the six estimates of panel A and, for useful exergy, the share of energy in costs and a weight of one half. The estimates use 111 countries that report output, primary energy and useful exergy from 1971 to 2019.}
\label{fig:knowledge}
\end{figure}

Figure~\ref{fig:knowledge}A shows the estimated weight of energy in production for the two measures of energy and the three horizons of estimation.
The weight is smallest over five years, although even there it is about three times the share of energy in costs.
Over twenty years it is much larger, but it depends on the year in which the differences start and ranges from about 0.4 to 0.8 (SI, Table~\ref{S-tab:gamma}).
These long run estimates are also imprecise.
When capital and labour enter the regression freely, the estimates move by at most 0.05, so the shared term does not drive them (SI, Table~\ref{S-tab:gamma}).
No estimate corrects for the joint choice of energy use and output, because we lack energy prices that vary across countries.
Measuring energy as useful exergy rather than as primary energy raises the weight in levels and over twenty years.

Figure~\ref{fig:knowledge}B shows why such large weights do not reduce the productivity residual.
Since 1980, both measures of energy have grown more slowly than the combined input of capital and labour.
When energy is given more weight, the growth of total inputs therefore falls, and the part of output growth that inputs do not explain rises (SI, Corollary~\ref{S-cor:sign}).
This result follows from the accounting once energy grows more slowly than other inputs, so it does not depend on the precise weight.
Energy therefore cannot account for the productivity residual in these decades, whatever constant weight it is given.

Figure~\ref{fig:knowledge}C adds knowledge to the ledger of Q1 under the two ways of valuing it.
Valued at the cost of research, knowledge adds less than half a percent of world income, and the ledger stays close to zero at the central carbon price.
Valued through the productivity residual, knowledge adds about a tenth of world income, and the ledger becomes clearly positive at the central price.
Most of this value comes from measured productivity itself, because a zero weight of energy already gives more than half of it (SI, section~\ref{S-sec:rd}).
The weight of energy therefore matters for the size of this entry but not for the sign of the ledger.
This entry is also the least certain, because the productivity residual contains institutions and errors of measurement as well as knowledge.
At the lowest discount rate, the ledger is clearly negative with knowledge at the cost of research and close to zero with knowledge valued through productivity.
The answer to Q3 is that energy does not explain the productivity residual.
The sign of the ledger depends on whether this residual is counted as knowledge and on how strongly future damage is discounted.
The next section places these three answers in the literature.

\section{Discussion}
\label{sec:discussion}

We asked whether the growth of the world economy adds wealth once nature, the future and knowledge are entered in one ledger.
The ledger combines adjusted net savings, a social cost of carbon by year of emission, an exergy decomposition and a split of productivity~\cite{hamilton1999genuine, brockway2024pfu}.

First, the material part of the ledger is close to zero at the central price, and its sign is set by the discount rate.
Published adjusted net savings report steady positive wealth creation for the world~\cite{lange2018cwon}, and so do estimates of inclusive wealth that rely on similar carbon prices~\cite{managi2018iwr}.
The gap between the two results comes from the value given to emissions.
At the prices that recent damage models support~\cite{rennert2022scc}, the gains of the market are paid for mainly by people who will live later.
Earlier work has shown that the stock of natural capital per person has fallen while produced capital has grown~\cite{dasgupta2021economics}.
Our ledger adds that yearly climate damage is of the same size as market investment.
Transfers between rich and poor countries, which studies of unequal exchange measure~\cite{hickel2022drain}, cancel at the level of the world.
Our ledger therefore names nature and future generations as the parties that pay, and it does not show how the loss is shared among living countries.

Second, the draw of exergy grew at more than half the rate of output, so the decoupling of output from this draw has been partial.
This agrees with the view that the economy is an open system that lives on a flow of low entropy energy from its environment~\cite{georgescu1971entropy}.
It also agrees with reviews that find decoupling of output from energy to be relative rather than absolute~\cite{haberl2020decoupling}.
Gains in conversion efficiency are real and steady~\cite{brockway2024pfu}, but they have not kept pace with the growth of the draw.
Earlier work also finds that growth slows when spending on energy takes a large share of output~\cite{fizaine2016expenditure, king2015expenditure}.

Third, the productivity residual does not turn into energy when energy is given a large constant weight.
Our long run weights are imprecise and depend on the start year.
Only the larger of them lie near those of Kümmel and of Ayres and Warr~\cite{kummel2014energy, ayres2005accounting}.
Even such weights do not absorb the residual, because energy grew more slowly than capital and labour after 1980.
Those studies, however, let the weights change over time and cover most of the twentieth century, when useful work grew faster than capital and labour~\cite{warr2010exergy}.
Our result therefore holds for constant weights after 1971 and does not reject the thermodynamic view for earlier periods.
The residual itself measures more than ideas, as the first study of growth accounting already noted~\cite{solow1957technical}.
This result is consistent with the view that ideas are a source of growth that does not use up stocks~\cite{romer1990endogenous}.
The value of knowledge in the ledger, however, depends on the method.
Measured at the cost of research, knowledge is small, because research is only one part of the intangible investment that firms make~\cite{corrado2009intangible}.
Measured through the productivity of all wealth, as Arrow and colleagues propose~\cite{arrow2012sustainability}, it is large enough to make the world ledger positive.
Most of this value comes from measured productivity, so the sign of the ledger rests on whether that productivity is counted as new knowledge.

The study has limits that point to further work.
The social cost of carbon is uncertain, and its value depends on the discount rate and on the damage model~\cite{nordhaus2017revisiting, stern2007review}.
The prices before 2020 are extended from later values, and a price held at its value for 2020 makes the early decades clearly negative.
The ledger also leaves out losses of biodiversity, soils and fish stocks, which would make it more negative~\cite{dasgupta2021economics}.
It leaves out intangible capital beyond research, which would make it more positive~\cite{corrado2009intangible}.
Our estimates of the weight of energy also ignore that output and energy use may drive each other.
Differences in energy prices across countries could identify this weight in further work.
A test against future consumption, built as in earlier work~\cite{ferreira2008comprehensive}, gives coefficients near one over thirty years (SI, section~\ref{S-sec:consumption}).
Market investment alone does as well in that test, so it cannot confirm the climate entry.

Taken together, the three answers say that world growth since 1990 has not added material wealth at the central social cost of carbon.
At that price, its material cost has fallen mainly on people who will live later.
What growth has added is a positive productivity residual, which contains new knowledge as well as institutions and errors of measurement.
Whether this residual outweighs the material losses depends on how it is valued and on how much weight the welfare of future people receives~\cite{arrow2004consuming, solow1974intergenerational}.

\section*{CRediT authorship contribution statement}
\textbf{Toan Thang Nguyen:} Conceptualization, Methodology, Software, Formal analysis, Data curation, Visualization, Writing (original draft), Writing (review and editing).

\section*{Declaration of competing interest}
The author declares no known competing financial interests or personal relationships that could have appeared to influence the work reported in this paper.

\section*{Data availability}
All data are public and are cited in the text. The code that builds the ledger and the figures will be made available on publication.

\section*{Declaration of generative AI and AI-assisted technologies in the writing process}
During the preparation of this work the author used Claude (Anthropic) to assist with the writing and with the code for the analysis. After using this tool, the author reviewed and edited the content as needed and takes full responsibility for the content of the publication.

\section*{Funding}
This research did not receive any specific grant from funding agencies in the public, commercial or not-for-profit sectors.

\bibliographystyle{elsarticle-num}
\bibliography{refs}

@article{dasgupta2000net,
  author = {DASGUPTA, PARTHA and MÄLER, KARL-GÖRAN},
  title = {Net national product, wealth, and social well-being},
  journal = {Environment and Development Economics},
  year = {2000},
  volume = {5},
  number = {1},
  pages = {69--93},
  doi = {10.1017/S1355770X00000061}
}

@article{arrow2012sustainability,
  author = {Arrow, Kenneth J. and Dasgupta, Partha and Goulder, Lawrence H. and Mumford, Kevin J. and Oleson, Kirsten},
  title = {Sustainability and the measurement of wealth},
  journal = {Environment and Development Economics},
  year = {2012},
  volume = {17},
  number = {3},
  pages = {317--353},
  doi = {10.1017/S1355770X12000137}
}

@article{arrow2004consuming,
  author = {Arrow, Kenneth and Dasgupta, Partha and Goulder, Lawrence and Daily, Gretchen and Ehrlich, Paul and Heal, Geoffrey and Levin, Simon and Mäler, Karl-Göran and Schneider, Stephen and Starrett, David and Walker, Brian},
  title = {Are We Consuming Too Much?},
  journal = {Journal of Economic Perspectives},
  year = {2004},
  volume = {18},
  number = {3},
  pages = {147--172},
  doi = {10.1257/0895330042162377}
}

@article{hamilton1999genuine,
  author = {Hamilton, K. and Clemens, M.},
  title = {Genuine Savings Rates in Developing Countries},
  journal = {The World Bank Economic Review},
  year = {1999},
  volume = {13},
  number = {2},
  pages = {333--356},
  doi = {10.1093/wber/13.2.333}
}

@article{hamilton2007savings,
  author = {Hamilton, Kirk and Withagen, Cees},
  title = {Savings growth and the path of utility},
  journal = {Canadian Journal of Economics/Revue canadienne d'économique},
  year = {2007},
  volume = {40},
  number = {2},
  pages = {703--713},
  doi = {10.1111/j.1365-2966.2007.00427.x}
}

@article{ferreira2008comprehensive,
  author = {Ferreira, Susana and Hamilton, Kirk and Vincent, Jeffrey R.},
  title = {Comprehensive Wealth and Future Consumption: Accounting for Population Growth},
  journal = {The World Bank Economic Review},
  year = {2008},
  volume = {22},
  number = {2},
  pages = {233--248},
  doi = {10.1093/wber/lhn008}
}

@article{pearce1993capital,
  author = {Pearce, David W. and Atkinson, Giles D.},
  title = {Capital theory and the measurement of sustainable development: an indicator of “weak” sustainability},
  journal = {Ecological Economics},
  year = {1993},
  volume = {8},
  number = {2},
  pages = {103--108},
  doi = {10.1016/0921-8009(93)90039-9}
}

@article{weitzman1976welfare,
  author = {Weitzman, Martin L.},
  title = {On the Welfare Significance of National Product in a Dynamic Economy},
  journal = {The Quarterly Journal of Economics},
  year = {1976},
  volume = {90},
  number = {1},
  pages = {156},
  doi = {10.2307/1886092}
}

@article{solow1974intergenerational,
  author = {Solow, R. M.},
  title = {Intergenerational Equity and Exhaustible Resources},
  journal = {The Review of Economic Studies},
  year = {1974},
  volume = {41},
  pages = {29},
  doi = {10.2307/2296370}
}

@article{polasky2015inclusive,
  author = {Polasky, Stephen and Bryant, Benjamin and Hawthorne, Peter and Johnson, Justin and Keeler, Bonnie and Pennington, Derric},
  title = {Inclusive Wealth as a Metric of Sustainable Development},
  journal = {Annual Review of Environment and Resources},
  year = {2015},
  volume = {40},
  number = {1},
  pages = {445--466},
  doi = {10.1146/annurev-environ-101813-013253}
}

@book{georgescu1971entropy,
  author = {Georgescu-Roegen, Nicholas},
  title = {The Entropy Law and the Economic Process},
  publisher = {Harvard University Press},
  year = {1971},
  doi = {10.4159/harvard.9780674281653}
}

@article{ayres2005accounting,
  author = {Ayres, Robert U. and Warr, Benjamin},
  title = {Accounting for growth: the role of physical work},
  journal = {Structural Change and Economic Dynamics},
  year = {2005},
  volume = {16},
  number = {2},
  pages = {181--209},
  doi = {10.1016/j.strueco.2003.10.003}
}

@article{kummel2014energy,
  author = {Kümmel, Reiner and Lindenberger, Dietmar},
  title = {How energy conversion drives economic growth far from the equilibrium of neoclassical economics},
  journal = {New Journal of Physics},
  year = {2014},
  volume = {16},
  number = {12},
  pages = {125008},
  doi = {10.1088/1367-2630/16/12/125008}
}

@article{brockway2024pfu,
  author = {E Brockway, Paul and Kuperus Heun, Matthew and Marshall, Zeke and Aramendia, Emmanuel and Steenwyk, Paul and Relph, Thomas and Widjanarko, Michelle and (James) Kim, Jeonghoo and Sainju, Anjana and Irtube, Julian},
  title = {A country-level primary-final-useful (CL-PFU) energy and exergy database: overview of its construction and 1971–2020 world-level efficiency results},
  journal = {Environmental Research: Energy},
  year = {2024},
  volume = {1},
  number = {2},
  pages = {025005},
  doi = {10.1088/2753-3751/ad4e39}
}

@article{haberl2020decoupling,
  author = {Haberl, Helmut and Wiedenhofer, Dominik and Virág, Doris and Kalt, Gerald and Plank, Barbara and Brockway, Paul and Fishman, Tomer and Hausknost, Daniel and Krausmann, Fridolin and Leon-Gruchalski, Bartholomäus and Mayer, Andreas and Pichler, Melanie and Schaffartzik, Anke and Sousa, Tânia and Streeck, Jan and Creutzig, Felix},
  title = {A systematic review of the evidence on decoupling of GDP, resource use and GHG emissions, part II: synthesizing the insights},
  journal = {Environmental Research Letters},
  year = {2020},
  volume = {15},
  number = {6},
  pages = {065003},
  doi = {10.1088/1748-9326/ab842a}
}

@article{rennert2022scc,
  author = {Rennert, Kevin and Errickson, Frank and Prest, Brian C. and Rennels, Lisa and Newell, Richard G. and Pizer, William and Kingdon, Cora and Wingenroth, Jordan and Cooke, Roger and Parthum, Bryan and Smith, David and Cromar, Kevin and Diaz, Delavane and Moore, Frances C. and Müller, Ulrich K. and Plevin, Richard J. and Raftery, Adrian E. and Ševčíková, Hana and Sheets, Hannah and Stock, James H. and Tan, Tammy and Watson, Mark and Wong, Tony E. and Anthoff, David},
  title = {Comprehensive evidence implies a higher social cost of CO2},
  journal = {Nature},
  year = {2022},
  volume = {610},
  number = {7933},
  pages = {687--692},
  doi = {10.1038/s41586-022-05224-9}
}

@article{feenstra2015pwt,
  author = {Feenstra, Robert C. and Inklaar, Robert and Timmer, Marcel P.},
  title = {The Next Generation of the Penn World Table},
  journal = {American Economic Review},
  year = {2015},
  volume = {105},
  number = {10},
  pages = {3150--3182},
  doi = {10.1257/aer.20130954}
}

@article{hickel2022drain,
  author = {Hickel, Jason and Dorninger, Christian and Wieland, Hanspeter and Suwandi, Intan},
  title = {Imperialist appropriation in the world economy: Drain from the global South through unequal exchange, 1990–2015},
  journal = {Global Environmental Change},
  year = {2022},
  volume = {73},
  pages = {102467},
  doi = {10.1016/j.gloenvcha.2022.102467}
}

@article{solow1957technical,
  author = {Solow, Robert M.},
  title = {Technical Change and the Aggregate Production Function},
  journal = {The Review of Economics and Statistics},
  year = {1957},
  volume = {39},
  number = {3},
  pages = {312},
  doi = {10.2307/1926047}
}

@article{romer1990endogenous,
  author = {Romer, Paul M.},
  title = {Endogenous Technological Change},
  journal = {Journal of Political Economy},
  year = {1990},
  volume = {98},
  number = {5, Part 2},
  pages = {S71--S102},
  doi = {10.1086/261725}
}

@article{galor2000population,
  author = {Galor, Oded and Weil, David N},
  title = {Population, Technology, and Growth: From Malthusian Stagnation to the Demographic Transition and Beyond},
  journal = {American Economic Review},
  year = {2000},
  volume = {90},
  number = {4},
  pages = {806--828},
  doi = {10.1257/aer.90.4.806}
}

@article{stern2011energy,
  author = {Stern, David I.},
  title = {The role of energy in economic growth},
  journal = {Annals of the New York Academy of Sciences},
  year = {2011},
  volume = {1219},
  number = {1},
  pages = {26--51},
  doi = {10.1111/j.1749-6632.2010.05921.x}
}

@article{stern2012industrial,
  author = {Stern, David I. and Kander, Astrid},
  title = {The Role of Energy in the Industrial Revolution and Modern Economic Growth},
  journal = {The Energy Journal},
  year = {2012},
  volume = {33},
  number = {3},
  pages = {125--152},
  doi = {10.5547/01956574.33.3.5}
}

@book{wrigley2010energy,
  author = {Wrigley, E. A.},
  title = {Energy and the English Industrial Revolution},
  publisher = {Cambridge University Press},
  year = {2010},
  doi = {10.1017/CBO9780511779619}
}

@article{king2015expenditure,
  author = {King, Carey and Maxwell, John and Donovan, Alyssa},
  title = {Comparing World Economic and Net Energy Metrics, Part 2: Total Economy Expenditure Perspective},
  journal = {Energies},
  year = {2015},
  volume = {8},
  number = {11},
  pages = {12975--12996},
  doi = {10.3390/en81112347}
}

@article{fizaine2016expenditure,
  author = {Fizaine, Florian and Court, Victor},
  title = {Energy expenditure, economic growth, and the minimum EROI of society},
  journal = {Energy Policy},
  year = {2016},
  volume = {95},
  pages = {172--186},
  doi = {10.1016/j.enpol.2016.04.039}
}

@article{nordhaus2017revisiting,
  author = {Nordhaus, William D.},
  title = {Revisiting the social cost of carbon},
  journal = {Proceedings of the National Academy of Sciences},
  year = {2017},
  volume = {114},
  number = {7},
  pages = {1518--1523},
  doi = {10.1073/pnas.1609244114}
}

@book{stern2007review,
  author = {Stern, Nicholas},
  title = {The Economics of Climate Change},
  publisher = {Cambridge University Press},
  year = {2007},
  doi = {10.1017/CBO9780511817434}
}

@article{corrado2009intangible,
  author = {Corrado, Carol and Hulten, Charles and Sichel, Daniel},
  title = {INTANGIBLE CAPITAL AND U.S. ECONOMIC GROWTH},
  journal = {Review of Income and Wealth},
  year = {2009},
  volume = {55},
  number = {3},
  pages = {661--685},
  doi = {10.1111/j.1475-4991.2009.00343.x}
}

@article{griliches1979rd,
  author = {Griliches, Zvi},
  title = {Issues in Assessing the Contribution of Research and Development to Productivity Growth},
  journal = {The Bell Journal of Economics},
  year = {1979},
  volume = {10},
  number = {1},
  pages = {92},
  doi = {10.2307/3003321}
}

@article{kremer1993population,
  author = {Kremer, M.},
  title = {Population Growth and Technological Change: One Million B.C. to 1990},
  journal = {The Quarterly Journal of Economics},
  year = {1993},
  volume = {108},
  number = {3},
  pages = {681--716},
  doi = {10.2307/2118405}
}

@article{steffen2015acceleration,
  author = {Steffen, Will and Broadgate, Wendy and Deutsch, Lisa and Gaffney, Owen and Ludwig, Cornelia},
  title = {The trajectory of the Anthropocene: The Great Acceleration},
  journal = {The Anthropocene Review},
  year = {2015},
  volume = {2},
  number = {1},
  pages = {81--98},
  doi = {10.1177/2053019614564785}
}

@article{krausmann2009materials,
  author = {Krausmann, Fridolin and Gingrich, Simone and Eisenmenger, Nina and Erb, Karl-Heinz and Haberl, Helmut and Fischer-Kowalski, Marina},
  title = {Growth in global materials use, GDP and population during the 20th century},
  journal = {Ecological Economics},
  year = {2009},
  volume = {68},
  number = {10},
  pages = {2696--2705},
  doi = {10.1016/j.ecolecon.2009.05.007}
}

@book{lange2018cwon,
  author = {Lange, Glenn-Marie and Wodon, Quentin and Carey, Kevin},
  title = {The Changing Wealth of Nations 2018: Building a Sustainable Future},
  publisher = {Washington, DC: World Bank},
  year = {2017},
  doi = {10.1596/978-1-4648-1046-6}
}

@book{managi2018iwr,
  author = {Managi, Shunsuke and Kumar, Pushpam},
  title = {Inclusive Wealth Report 2018},
  publisher = {Routledge},
  year = {2018},
  doi = {10.4324/9781351002080}
}

@article{warr2010exergy,
  author = {Warr, Benjamin and Ayres, Robert and Eisenmenger, Nina and Krausmann, Fridolin and Schandl, Heinz},
  title = {Energy use and economic development: A comparative analysis of useful work supply in Austria, Japan, the United Kingdom and the US during 100years of economic growth},
  journal = {Ecological Economics},
  year = {2010},
  volume = {69},
  number = {10},
  pages = {1904--1917},
  doi = {10.1016/j.ecolecon.2010.03.021}
}

@book{dasgupta2021economics,
  author = {Dasgupta, Partha},
  title = {The Economics of Biodiversity: The {Dasgupta} Review},
  publisher = {HM Treasury},
  address = {London},
  year = {2021}
}

@techreport{epa2023scghg,
  author = {{U.S. Environmental Protection Agency}},
  title = {Report on the Social Cost of Greenhouse Gases: Estimates Incorporating Recent Scientific Advances},
  institution = {U.S. Environmental Protection Agency},
  address = {Washington, DC},
  year = {2023}
}

@misc{worldbank2024wdi,
  author = {{World Bank}},
  title = {World Development Indicators},
  howpublished = {World Bank, Washington, DC},
  year = {2024}
}

@misc{marshall2024pfudata,
  author = {Marshall, Zeke and Brockway, Paul and Heun, Matthew and Aramendia, Emmanuel and Steenwyk, Paul and Relph, Thomas William and Widjanarko, Michelle and Kim, Jeonghoo and Sainju, Anjana and Iturbe Franzius, Julian},
  title = {A Country-Level Primary-Final-Useful ({CL-PFU}) Energy and Exergy Database v1.2, 1960 to 2020},
  howpublished = {University of Leeds},
  year = {2024},
  doi = {10.5518/1199}
}

@misc{owid2024co2,
  author = {{Our World in Data}},
  title = {{CO$_2$} and Greenhouse Gas Emissions Dataset},
  howpublished = {Global Change Data Lab, Oxford},
  year = {2024}
}

\clearpage
\appendix
\setcounter{section}{0}\setcounter{equation}{0}\setcounter{table}{0}\setcounter{figure}{0}
\renewcommand{\thesection}{S\arabic{section}}
\renewcommand{\theequation}{S\arabic{equation}}
\renewcommand{\thetable}{S\arabic{table}}
\renewcommand{\thefigure}{S\arabic{figure}}
\renewcommand{\theproposition}{S\arabic{proposition}}
\renewcommand{\thecorollary}{S\arabic{corollary}}
\renewcommand{\theHsection}{S\arabic{section}}
\renewcommand{\theHequation}{S\arabic{equation}}
\renewcommand{\theHtable}{S\arabic{table}}
\renewcommand{\theHfigure}{S\arabic{figure}}
\begin{center}{\Large\bfseries Supplementary Information}\end{center}

This appendix gives the data, the derivations and the estimates behind the main text.
Sections~\ref{S-sec:data} to~\ref{S-sec:rd} follow the order of the Methods, and sections~\ref{S-sec:consumption} and~\ref{S-sec:groups} report two checks of the ledger.

\section{Data and sample}
\label{S-sec:data}

This section lists the sources and the rules that select the countries in each year.
The entries of the ledger come from the World Development Indicators~\cite{worldbank2024wdi}.
The series are NY.GNS.ICTR.CD for gross saving, NY.ADJ.DKAP.CD for the wear of capital and NY.ADJ.AEDU.CD for spending on education.
Depletion uses NY.ADJ.DNGY.CD, NY.ADJ.DMIN.CD and NY.ADJ.DFOR.CD, and damage from fine particles uses NY.ADJ.DPEM.CD.
All series are in current United States dollars and are converted to shares of the gross national income of the reporting countries.
Climate damage is computed from world emissions and is divided by world gross national income.
Adding the two kinds of shares assumes that countries without data save and deplete at the same rates as countries with data.
In each year, a country enters the ledger only if it reports every entry.
This gives between 88 and 149 countries, which cover between 73 and 97 percent of world income.
Greenhouse gas emissions, including emissions from land use, come from the dataset of Our World in Data~\cite{owid2024co2}.
Exergy comes from version 1.2 of the country level primary, final and useful database~\cite{marshall2024pfudata}.
We use the rows that combine the energy balances with muscle work and that report gross values.
Output, capital and labour inputs and total factor productivity come from version 11.0 of the Penn World Table~\cite{feenstra2015pwt}, and comprehensive wealth comes from the Changing Wealth of Nations accounts~\cite{lange2018cwon}.
With these sources fixed, the next section derives the ledger.

\section{The ledger and the balancing carbon price}
\label{S-sec:ledger}

This section states the ledger and solves it for the carbon price at which it is zero.
Let $Y^n_t$ be the gross national income of the reporting countries in year $t$.
The ledger of equation~\eqref{eq:ledger} in the main text, as a share of income, is
\begin{equation}
\frac{\Delta W_t}{Y^n_t} = \frac{S_t - D_t + B_t - R^e_t - R^m_t - R^f_t - H_t}{Y^n_t} - \frac{p_t\,G_t}{Y^n_t} + \frac{V_t}{Y^n_t}.
\label{S-eq:ledgershare}
\end{equation}
Set $V_t=0$ and write $M_t = S_t - D_t + B_t - R^e_t - R^m_t - R^f_t - H_t$ for the material entries other than climate.
The ledger without knowledge is zero exactly when the carbon price equals
\begin{equation}
p^{\ast}_t = \frac{M_t}{G_t}.
\label{S-eq:balance}
\end{equation}
The ledger without knowledge is positive when $p_t < p^{\ast}_t$ and negative when $p_t > p^{\ast}_t$.
Panel C of Figure~\ref{fig:ledger} shows $p^{\ast}_t$ against the social cost of carbon for carbon dioxide alone and for all greenhouse gases.
From 1990 to 2021, the ratio $p^{\ast}_t/p_t$ at the central price lies between 0.78 and 1.11 for all greenhouse gases and between 0.99 and 1.4 for carbon dioxide alone.
This ratio stays near one because emissions of greenhouse gases per unit of world output fell by about 2.1 percent per year, close to the yearly growth of the price.
For carbon dioxide alone, $G_t$ in equation~\eqref{S-eq:balance} is replaced by the emissions of carbon dioxide including land use.
Table~\ref{S-tab:ledger} reports the decade averages of each entry.
The ledger therefore turns on the price $p_t$, which the next section constructs.

\begin{table}[t]
\centering
\caption{\textbf{Climate damage at the central price is of the same size as market investment in every decade.} Entries of the ledger at a discount rate of two percent, averaged by decade, in percent of income. Climate damage is a share of world income, and the other entries are shares of the income of the reporting countries.}
\label{S-tab:ledger}
\begin{tabular}{lrrr}
\toprule
Entry & 1990 to 1999 & 2000 to 2009 & 2010 to 2021 \\
\midrule
Market investment $S_t-D_t+B_t$ & 11.72 & 12.28 & 13.04 \\
Depletion of nature $R^e_t+R^m_t+R^f_t$ & $-0.76$ & $-1.32$ & $-1.25$ \\
Fine particles $H_t$ & $-0.30$ & $-0.21$ & $-0.23$ \\
Climate damage $p_tG_t$ & $-11.06$ & $-10.95$ & $-11.42$ \\
\midrule
Net & $-0.41$ & $-0.21$ & $0.15$ \\
\bottomrule
\end{tabular}
\end{table}

\section{The carbon price path}
\label{S-sec:price}

This section gives the path of the social cost of carbon used in the ledger.
The Environmental Protection Agency reports the social cost of carbon dioxide for the emission years 2020 and 2030 at three near term discount rates~\cite{epa2023scghg}.
In 2020 dollars, the values are 120 and 140 at two and a half percent and 190 and 230 at two percent.
At one and a half percent they are 340 and 380.
For each discount rate, let $p_{2020}$ and $p_{2030}$ be these values.
The price in year $t$ is
\begin{equation}
p_t = p_{2020}\left(\frac{p_{2030}}{p_{2020}}\right)^{(t-2020)/10},
\label{S-eq:price}
\end{equation}
which grows at the same yearly rate before and after 2020.
At two percent, the yearly growth rate is $(230/190)^{1/10}-1$, which is about 1.9 percent.
Each price is converted from 2020 dollars to current dollars with the deflator of world output.
This deflator is world output at current prices divided by world output at constant prices.
Damage from other greenhouse gases is valued at the price of carbon dioxide per tonne of carbon dioxide equivalent.
The prices before 2020 thus follow from equation~\eqref{S-eq:price} and are not estimated directly.
Because emissions per unit of world output fell at about the same rate as this path rises, the path keeps climate damage at a nearly constant share of income.
To show how much the result rests on this choice, Table~\ref{S-tab:flat} holds the price at its value for 2020 in all earlier years.
This path values past emissions at the damage of a tonne emitted in 2020, so it gives an upper bound on past damage rather than a second central case.
With this flat path, the material ledger at two percent is clearly negative in the 1990s and approaches zero only after 2010.
The sign of the material ledger therefore depends on both the discount rate and the path of the price before 2020.

\begin{table}[t]
\centering
\caption{\textbf{An upper bound on past damage makes the early decades clearly negative.} Net wealth creation without knowledge, in percent of income, when the price before 2020 is held at its value for 2020.}
\label{S-tab:flat}
\begin{tabular}{lccc}
\toprule
Discount rate behind $p_t$ & 1990 to 1999 & 2000 to 2009 & 2010 to 2021 \\
\midrule
2.5 percent & $-0.7$ & 1.4 & 3.7 \\
2 percent & $-7.4$ & $-4.0$ & $-0.9$ \\
1.5 percent & $-21.6$ & $-15.6$ & $-10.8$ \\
\bottomrule
\end{tabular}
\end{table}

\section{The exergy decomposition}
\label{S-sec:decomp}

This section derives the three physical sources of growth.
Let $\eta_t = X^u_t / X^p_t$ be the efficiency with which primary exergy is converted into useful exergy.
World output can be written as the identity
\begin{equation}
Y_t = X^p_t \cdot \eta_t \cdot \frac{Y_t}{X^u_t}.
\end{equation}
Taking logs and differences gives
\begin{equation}
g(Y_t) = g(X^p_t) + g(\eta_t) + g\!\left(\frac{Y_t}{X^u_t}\right),
\label{S-eq:decomp}
\end{equation}
where $g(\cdot)$ is the yearly growth rate in logs.
Exergy is the world total of the database, and output is world output at constant prices (series NY.GDP.MKTP.KD for the world)~\cite{worldbank2024wdi}.
From 1971 to 2019, output grew by 3.13 percent per year.
Of this growth, 1.94 is accounted for by primary exergy, 0.58 by efficiency and 0.61 by output per unit of useful exergy.
Efficiency rose from 0.115 to 0.152 over the same period.
In log differences the sum is exact, so no term depends on the order in which the terms are written.
The choice lies in the chain itself, which runs from primary exergy to useful exergy and then to output.
The ratio $g(X^p_t)/g(Y_t)$, which is 0.62 from 1971 to 2019, is the elasticity of exergy use with respect to output that studies of decoupling report~\cite{haberl2020decoupling}.
Because the decomposition assigns no cause, the next section estimates the weight of energy in production.

\section{Energy and knowledge in productivity}
\label{S-sec:gamma}

This section shows how a weight of energy changes the productivity residual.
The Penn World Table measures total factor productivity growth as
\begin{equation}
g(\mathrm{TFP}_t) = g(Y_t) - g(X_t),
\end{equation}
where $g(X_t)$ is the growth of capital and labour weighted by their shares in income~\cite{feenstra2015pwt}.
Suppose instead that output is $Y_t = A_t\,X_t^{1-\gamma}E_t^{\gamma}$, where $E_t$ is energy and $A_t$ is the productivity residual.

\begin{proposition}
\label{S-prop:split}
Under this production function, the growth of the productivity residual is
\begin{equation}
g(A_t) = g(\mathrm{TFP}_t) - \gamma\left[g(E_t) - g(X_t)\right].
\label{S-eq:split}
\end{equation}
\end{proposition}

\begin{proof}
Taking logs and differences of the production function gives $g(Y_t) = g(A_t) + (1-\gamma)g(X_t) + \gamma g(E_t)$.
Solving for $g(A_t)$ gives $g(A_t) = g(Y_t) - g(X_t) - \gamma\left[g(E_t)-g(X_t)\right]$.
Replacing $g(Y_t)-g(X_t)$ by $g(\mathrm{TFP}_t)$ gives equation~\eqref{S-eq:split}.
\end{proof}

\begin{corollary}
\label{S-cor:sign}
The growth of the productivity residual rises with $\gamma$ when energy grows more slowly than capital and labour, and falls with $\gamma$ when energy grows faster.
\end{corollary}

\begin{proof}
Differentiating equation~\eqref{S-eq:split} with respect to $\gamma$ gives $g(X_t)-g(E_t)$, which is positive exactly when $g(E_t) < g(X_t)$.
\end{proof}

Rearranging equation~\eqref{S-eq:split} gives the regression
\begin{equation}
\Delta \ln \mathrm{TFP}_{i,t} = \gamma\,\Delta \ln \frac{E_{i,t}}{X_{i,t}} + \mu_i + \tau_t + \varepsilon_{i,t},
\label{S-eq:reg}
\end{equation}
where $i$ is a country, $\mu_i$ and $\tau_t$ are country and year effects and $\varepsilon_{i,t}$ is the error.
We fit equation~\eqref{S-eq:reg} over 111 countries from 1971 to 2019 and weight each country by its output.
The five year version uses differences over five years with both effects.
The twenty year version uses differences over twenty years with year effects only, and the levels version replaces differences by levels with both effects.
The two sets of twenty year differences start in 1975 and in 1979, so their periods overlap by sixteen years.
Each set alone has 167 observations from 109 countries and gives $\gamma$ between 0.40 and 0.61 for primary energy and between 0.42 and 0.84 for useful exergy.
The outcome and the regressor of equation~\eqref{S-eq:reg} share the growth of capital and labour, so errors in measured capital could move the estimate toward one.
We therefore also fit
\begin{equation}
\Delta \ln Y_{i,t} = a\,\Delta \ln X_{i,t} + \gamma\,\Delta \ln E_{i,t} + \mu_i + \tau_t + \varepsilon_{i,t},
\label{S-eq:regfree}
\end{equation}
in which capital and labour enter freely.
Table~\ref{S-tab:gamma} reports both versions with the number of observations.
The free estimates of $\gamma$ differ from the restricted ones by at most 0.05.
The restriction $a+\gamma=1$ is rejected at the five percent level only in the five year version with useful exergy, where the p value is 0.0495.
None of the versions corrects for the joint choice of energy use and output, or for the rise in energy use that follows gains in efficiency.
World growth rates are averages of the country rates weighted by output.
From 1990 to 2019, total factor productivity grew by 0.66 percent per year and capital and labour by 2.84.
Primary energy grew by 2.01 and useful exergy by 2.30.
Because both measures of energy grew more slowly than capital and labour, Corollary~\ref{S-cor:sign} implies that each value of $\gamma$ raises the productivity residual above measured productivity.
This conclusion follows from the accounting and does not depend on the precision of the estimates.
Besides the six estimates, we use two fixed values with useful exergy, namely the share of energy in costs (0.06) and one half.
Over these eight values, the productivity residual grows by 0.69 to 1.09 percent per year.
Since $A_t$ also contains institutions, the allocation of resources, the use of capacity and errors of measurement, its growth is an upper estimate of the growth of knowledge.
The value of knowledge in the ledger is derived in the next section.

\begin{table}[t]
\centering
\caption{\textbf{The weight of energy rises with the horizon of estimation and hardly changes when capital and labour enter freely.} Estimates of $\gamma$ from the restricted equation~\eqref{S-eq:reg} and the free equation~\eqref{S-eq:regfree}, with standard errors clustered by country in brackets. The first twenty year row pools both sets of differences.}
\label{S-tab:gamma}
\begin{tabular}{lrcccc}
\toprule
 & & \multicolumn{2}{c}{Primary energy} & \multicolumn{2}{c}{Useful exergy} \\
Version & $N$ & Restricted & Free & Restricted & Free \\
\midrule
Five years & 853 & 0.19 (0.06) & 0.17 (0.06) & 0.19 (0.06) & 0.19 (0.06) \\
Levels & 4683 & 0.25 (0.20) & 0.27 (0.15) & 0.35 (0.19) & 0.35 (0.12) \\
Twenty years, both sets & 334 & 0.52 (0.20) & 0.51 (0.14) & 0.67 (0.25) & 0.63 (0.16) \\
Twenty years, from 1975 & 167 & 0.40 (0.22) & 0.38 (0.17) & 0.42 (0.24) & 0.37 (0.15) \\
Twenty years, from 1979 & 167 & 0.61 (0.17) & 0.59 (0.13) & 0.84 (0.25) & 0.80 (0.18) \\
\bottomrule
\end{tabular}
\end{table}

\section{Valuing knowledge}
\label{S-sec:rd}

This section defines the two values of knowledge in the ledger.
The first is the net investment in a stock of research.
Let $Q_t$ be spending on research and development.
The stock follows
\begin{equation}
K^R_t = (1-\delta)K^R_{t-1} + Q_t, \qquad K^R_{t_0} = \frac{Q_{t_0}}{g_Q + \delta},
\label{S-eq:rd}
\end{equation}
where $t_0=1996$, $g_Q$ is the average growth of world output from 1996 to 2019 and $\delta = 0.15$~\cite{griliches1979rd}.
World spending on research is the share of world output reported by the World Development Indicators (series GB.XPD.RSDV.GD.ZS), which starts in 1996.
Knowledge then enters the ledger as $V_t = Q_t - \delta K^R_{t-1}$, which from 1997 to 2019 was 0.39 percent of world output.
Since the 2008 System of National Accounts, many countries count spending on research as fixed investment, so part of this value already sits in gross saving.
The value at research cost is therefore an upper bound on what the ledger would otherwise miss from research.
The second value follows Arrow and colleagues~\cite{arrow2012sustainability}.
A rise in the productivity residual at rate $g(A_t)$ raises the productivity of all comprehensive wealth $W_t$, so that
\begin{equation}
V_t = g(A_t)\,W_t .
\label{S-eq:arrow}
\end{equation}
The ratio of comprehensive wealth to world income fell from 13.3 in 1997 to 9.9 in 2019.
These accounts value natural capital with their own prices, so equation~\eqref{S-eq:arrow} mixes two sets of prices and gives an indicative value.
We compute $V_t$ in each year from the output weighted world growth of the residual in that year and the ratio of wealth to income in that year, and we report the average from 1997 to 2019.
With $\gamma=0$, this average is 7.8 percent of income, because measured productivity grew by 0.67 percent per year and wealth was on average 11.5 times income.
For the eight values of $\gamma$, the residual grew by between 0.72 and 1.24 percent per year over the same years, so these values add between 0.6 and 6.4 points.
Most of the value therefore comes from measured productivity and not from the weight of energy.
Growth averaged from 1990 to 2019 together with a fixed ratio of 11.5 gives a smaller addition of 0.4 to 5.0 points.
The difference arises because energy grew further below capital and labour after 1997 than in the early 1990s.
For 1997 to 2019, the years with data on research spending, Table~\ref{S-tab:knowledge} reports the ledger under the two values.
The large gap between the two values is the reason the sign of the ledger depends on the method.

\begin{table}[t]
\centering
\caption{\textbf{The sign of the ledger depends on the value of knowledge and on the discount rate.} Net wealth creation from 1997 to 2019 in percent of income. Ranges cover eight values of $\gamma$, namely the six estimates of Table~\ref{S-tab:gamma}, the share of energy in costs and a value of one half.}
\label{S-tab:knowledge}
\begin{tabular}{lccc}
\toprule
Discount rate behind $p_t$ & 2.5 percent & 2 percent & 1.5 percent \\
\midrule
Without knowledge & 3.9 & 0.1 & $-10.8$ \\
Knowledge at research cost & 4.3 & 0.5 & $-10.4$ \\
Knowledge through productivity & 12.3 to 18.1 & 8.5 to 14.3 & $-2.4$ to 3.4 \\
\bottomrule
\end{tabular}
\end{table}

\section{Test against future consumption}
\label{S-sec:consumption}

\begin{figure}[t]
\centering
\includegraphics[width=\textwidth]{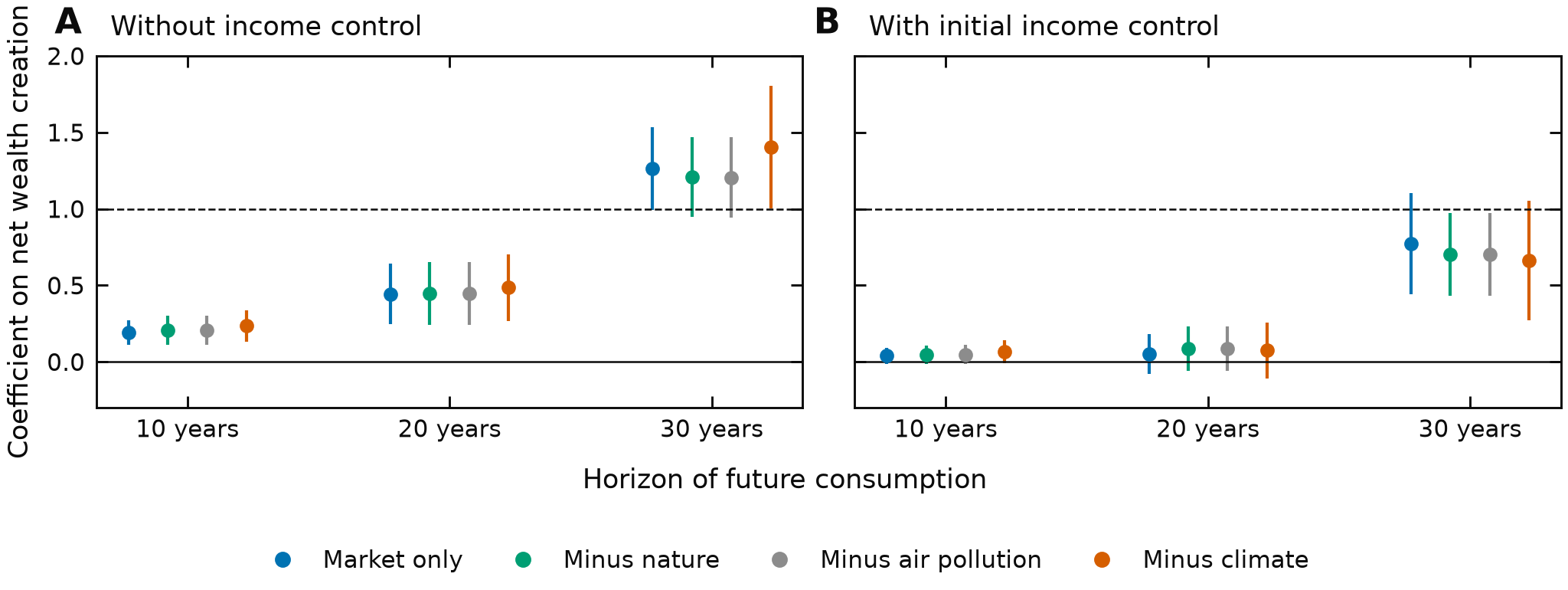}
\caption{\textbf{Over thirty years, the coefficient is close to one for every version of the ledger, including market investment alone.} Coefficient of the ledger in regressions of the present value of future changes in consumption per person at a discount rate of 5 percent, by horizon, for four versions of the ledger, with 95 percent confidence intervals. (A) Without a control for income. (B) With the log of income per person in the starting year. The dashed line marks the value of one predicted by theory.}
\label{S-fig:consumption}
\end{figure}

Theory requires that the ledger predicts the future change in consumption~\cite{weitzman1976welfare, hamilton2007savings}, and this section tests that prediction.
For country $i$, let $c_{i,t}$ be consumption per person at constant prices and $s_{i,t}$ the ledger per person.
The present value of future changes in consumption over $T$ years is
\begin{equation}
\Delta_{i,t}^{T} = \sum_{k=1}^{T}\frac{c_{i,t+k}-c_{i,t+k-1}}{(1+r)^{k}}.
\label{S-eq:pvc}
\end{equation}
Following Ferreira and colleagues~\cite{ferreira2008comprehensive}, we regress $\Delta_{i,t}^{T}$ on $s_{i,t}$ at a discount rate $r$ of 5 percent.
Each regression is run without and with the log of income per person in year $t$.
In steps of five years, the starting years are 1990 to 2010 for $T=10$, 1980 to 2000 for $T=20$ and 1990 alone for $T=30$.
The ledger is built in four steps.
The first is market investment alone, and the last is the full ledger, in which climate damage falls on each country in proportion to its share of world output.
In this test, climate damage counts carbon dioxide alone at the central price.
Theory predicts a coefficient of one.
Figure~\ref{S-fig:consumption} shows the estimates.
Over 30 years, with 64 countries, the coefficient lies between 1.2 and 1.4 without the income control and between 0.66 and 0.77 with it.
Over 10 and 20 years it lies between 0.04 and 0.48.
Market investment alone gives almost the same coefficients as the full ledger, so the entries for nature and climate add no power to predict consumption.
When depletion and climate damage enter as separate regressors, their coefficients have wide confidence intervals and are not identified.
Climate damage in this test is spread by shares of world output, so it varies little across countries beyond income, and the thirty year horizon rests on one starting year.
The test is therefore consistent with the ledger as a whole over long horizons, but it cannot confirm the entries for nature and climate.

\section{Income groups}
\label{S-sec:groups}

\begin{figure}[t]
\centering
\includegraphics[width=\textwidth]{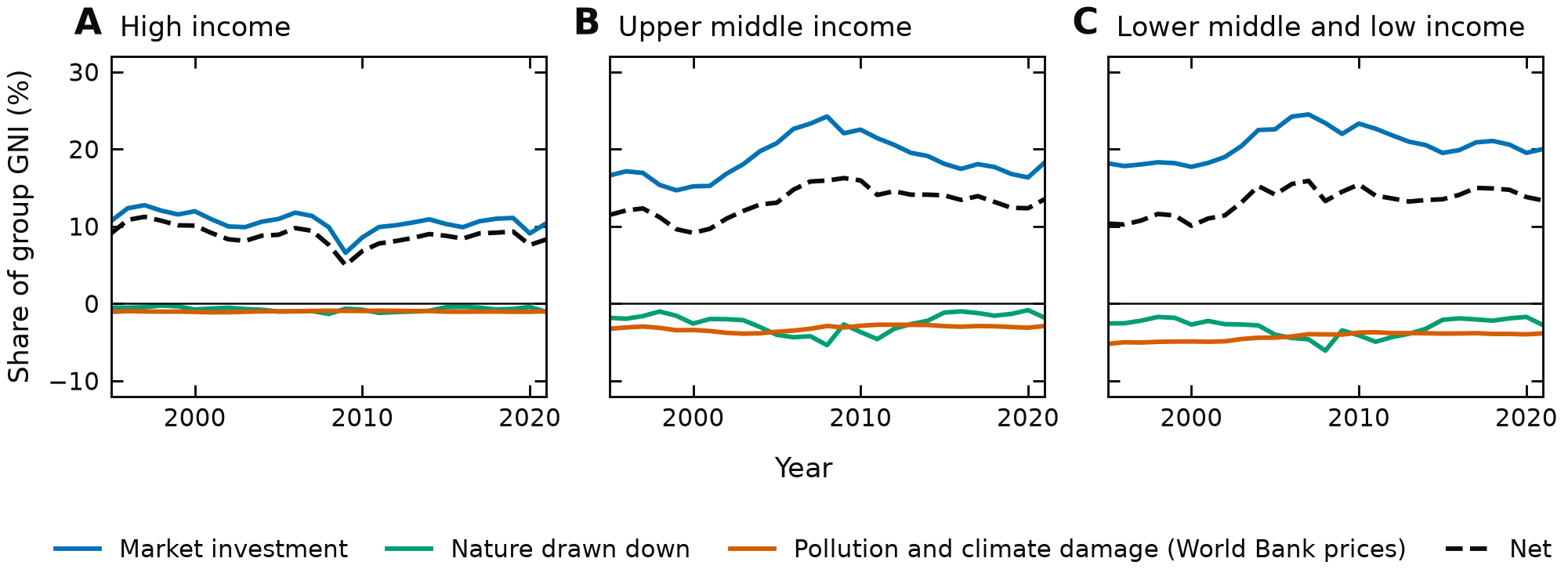}
\caption{\textbf{At the carbon price of the published accounts, every income group shows positive net creation.} Market investment, depletion of nature, damage from pollution and climate, and net creation from 1995 to 2021, in percent of the gross national income of each group. (A) High income. (B) Upper middle income. (C) Lower middle and low income.}
\label{S-fig:groups}
\end{figure}

This section splits the ledger by income group of the World Bank and uses the carbon price of the published accounts.
Figure~\ref{S-fig:groups} shows the entries for high income countries, upper middle income countries and the remaining countries from 1995 to 2021.
Emissions are assigned to the country that emits them.
From 2010 to 2021, market investment was about 10 percent of income in high income countries and about 19 to 21 percent in the other two groups.
As shares of income, the depletion of nature and the damage from pollution and climate were also about three times larger outside the high income group.
As in the published accounts~\cite{lange2018cwon}, every group shows positive net creation in every year at these low carbon prices.
At the level of the world, transfers between groups cancel, so this split does not change the totals of the main text.

\end{document}